\documentclass[runningheads]{llncs}
\usepackage[T1]{fontenc}
\usepackage[utf8,nocaptions]{vntex}
\usepackage{amsmath,amssymb}
\usepackage{algorithm}
\usepackage{algpseudocode}
\usepackage{marvosym}
\usepackage{tikz}
\usetikzlibrary{arrows.meta,positioning}
\usepackage{graphicx}
\spnewtheorem{assumption}{Assumption}{\bfseries}{\itshape}
\algnewcommand{\Input}{\State \textbf{Input:} }
\algnewcommand{\Output}{\State \textbf{Output:} }

\usepackage{hyperref}

\newcommand{\Envelope}{\Letter}

\usepackage{tikz}
\usetikzlibrary{arrows.meta,positioning}
\usepackage{graphicx}
\usepackage{pgfplots}
\usetikzlibrary{plotmarks}
\pgfplotsset{compat=1.18}

\usepackage{booktabs}
\usepackage{float}

\definecolor{icGray}{HTML}{626262}
\definecolor{icOrange}{HTML}{D55E00}
\definecolor{icBlue}{HTML}{0072B2}
\definecolor{icGreen}{HTML}{008564}
\definecolor{icPurple}{HTML}{8955A2}
\definecolor{icBrown}{HTML}{956B18}
\definecolor{icBlack}{HTML}{202020}

\pgfplotsset{
  ic axis/.style={
    width=\linewidth,
    height=4.5cm,
    axis lines=left,
    axis line style={line width=0.4pt},
    tick align=outside,
    tick style={line width=0.35pt},
    major tick length=2pt,
    tick label style={font=\scriptsize},
    label style={font=\scriptsize},
    xlabel={\(k\)},
    ylabel={Number of activated nodes},
    ylabel style={
      at={(ticklabel cs:0.5)},
      anchor=near ticklabel,
      yshift=-1pt
    },
    ymajorgrids,
    grid style={gray!22, line width=0.25pt},
    scaled ticks=false,
    legend columns=4,
    legend style={
      draw=none,
      fill=none,
      font=\scriptsize,
      cells={anchor=west},
      inner sep=0pt,
      /tikz/column 2/.style={column sep=5pt},
      /tikz/column 4/.style={column sep=5pt},
      /tikz/column 6/.style={column sep=5pt},
      /tikz/row 1/.style={row sep=2pt}
    }
  },
  ic random/.style={color=icGray, densely dashed, mark=o},
  ic degree/.style={color=icOrange, solid, mark=square},
  ic greedy/.style={color=icBlue, solid, mark=triangle*},
  ic lower/.style={color=icGreen, dashed, mark=diamond*},
  ic upper/.style={color=icPurple, dashdotted, mark=triangle},
  ic mds/.style={color=icBrown, densely dotted, mark=+},
  ic mdsh/.style={color=red!75!black, solid, mark=x},
  ic sandwich/.style={color=icBlack, densely dashed, mark=*}
}

\newcommand{\ICmethods}[1]{%
  #1{Random}     {ic random}  {Random}                {1}%
  #1{OutDegree}  {ic degree}  {Out-degree}            {2}%
  #1{Greedy}     {ic greedy}  {Direct Greedy}                {3}%
  #1{MDS_IC}     {ic mds}     {MDS\textsubscript{IC}} {4}%
  #1{MDS_H}      {ic mdsh}    {MDS\textsubscript{H}}  {8}%
  #1{LowerGreedy}{ic lower}   {LowerGreedy}           {5}%
  #1{UpperGreedy}{ic upper}   {UpperGreedy}           {6}%
  #1{Sandwich}   {ic sandwich}{Sandwich}              {7}%
}

\newcommand{\ICline}[4]{%
  \addplot[#2, line width=0.45pt, mark=none, forget plot]
    table[x=k, y={#1}, col sep=comma] {\ICfile};
}

\newcommand{\ICmarkers}[4]{%
  \pgfmathtruncatemacro{\ICphase}{round(#4*\ICstride/9)+1}%
  \addplot[
    #2, only marks, forget plot,
    mark repeat=\ICstride, mark phase=\ICphase,
    mark size=1.45pt, mark options={solid, line width=0.45pt}
  ] table[x=k, y={#1}, col sep=comma] {\ICfile};
}

\newcommand{\IClegendentry}[4]{%
  \addlegendimage{
    #2, line width=0.45pt, mark size=1.45pt,
    mark options={solid, line width=0.45pt}
  }%
  \addlegendentry{#3}%
}

\newcommand{\ICpanel}[3]{%
  \begingroup
  \def\ICfile{#1}%
  \def\ICstride{#2}%
  \begin{tikzpicture}
    \begin{axis}[ic axis,#3]
      \ICmethods{\ICline}
      \ICmethods{\ICmarkers}
      \ICmethods{\IClegendentry}
    \end{axis}
  \end{tikzpicture}%
  \endgroup
}

\begin{document}

\title{Rumor Blocking in Online Social Networks under the Independent Cascade Model with User Hesitation}
\titlerunning{Rumor Blocking with User Hesitation}

\author{Hoang Phi Dung\inst{1} \and Nguyen Hong Phuc\inst{2} \and Nguyen Van Bach\inst{3} \and Duong Khanh Ly\inst{2,4}\Envelope}

\authorrunning{H. P. Dung et al.}

\institute{Department of Mathematics, Faculty of Fundamental Sciences, Posts and Telecommunications Institute of Technology, Hanoi, Vietnam\\
\email{dunghp@ptit.edu.vn}
\and
Faculty of Information Technology, Posts and Telecommunications Institute of Technology, Hanoi, Vietnam\\
\email{PhucNH.B25KH101@stu.ptit.edu.vn},
\email{LyDK.B24CE169@stu.ptit.edu.vn}
\and
Faculty of Telecommunications, Posts and Telecommunications Institute of Technology, Hanoi, Vietnam\\
\email{BachNV.B25KD008@stu.ptit.edu.vn} 
\and 
Blockchain Laboratory, Posts and Telecommunications Institute of Technology, Hanoi, Vietnam}

\maketitle

\begin{abstract}
Rumor propagation in online social networks depends on both transmission between users and their willingness to share what they receive. We introduce IC-Hesitation, an extension of the classical Independent Cascade (IC) model, and show that its estimated rumor spread is at most that of standard IC under the same transmission probabilities and seed set. We study how to minimize estimated rumor spread by deleting a limited number of edges from a directed acyclic graph. The problem is NP-hard, and the spread reduction function need not be submodular. We construct monotone submodular lower and upper bounds and use them to develop a sandwich-based edge deletion algorithm with an instance-dependent approximation guarantee. On the Email-Eu and Congress Twitter networks, the algorithm attains the lowest estimated rumor spread among the methods compared at the budgets tested.

\end{abstract}

\section{Introduction}
Online social networks play a central role in communication and commerce. Connections within and across platforms allow information to reach large audiences through successive rounds of sharing. Understanding this process is important in both communication research and information security~\cite{Chen2014,Kempe2015,Shakarian2015,Khanh2026}. Two central problems are influence maximization (IM), which seeks to encourage diffusion~\cite{Kempe2015,Shakarian2015,Zhang2013}, and influence minimization (IMIN), which seeks to limit it~\cite{Pham2019,Yi2022,Dung2026,Wang2026}.

The classical Independent Cascade (IC) model studied by Kempe et al.~\cite{Kempe2003,Kempe2015} describes diffusion from an initial seed set $S_0$. At each time step $t$, newly activated nodes are added to $S_t$ to form $S_{t+1}$. The cascade proceeds through independent transmission attempts~\cite{Chen2014,Kempe2003}. Epidemic models from mathematical biology have also informed research on diffusion in computer science, data science, cybersecurity, network analysis, and malware analysis~\cite{Mieghem2009,Mieghem2012,Pastor-Satorras2015,Nowzari2016,Pare2020,Phuc2026}.

Research on rumor propagation draws on the classical Daley--Kendall model, reviewed by Dietz~\cite{Dietz1967}. Pearce~\cite{Pearce2000} studied stochastic rumor propagation by relating the SIR epidemic model to the Daley--Kendall and Maki--Thompson models. Other studies have investigated rumor propagation and control using dynamical systems and have evaluated heuristic algorithms experimentally~\cite{Chen2013,Tong2017,Yan2019}.
\vspace{1em}

\noindent\textit{Contributions}
\vspace{1em}

We introduce IC-Hesitation, an extension of the classical IC model~\cite{Kempe2003} that distinguishes receiving a rumor from deciding to share it. In standard IC, each newly activated node has one opportunity to transmit the rumor to each inactive out-neighbor and makes no further attempts~\cite{Kempe2015,Chen2014,Yan2019}. IC-Hesitation retains this single transmission round and introduces an intermediate state in which a user hesitates before deciding whether to share the rumor. Building on the rumor spread minimization problem studied by Yan et al.~\cite{Yan2019}, we analyze the reduction in estimated rumor spread obtained by deleting edges. The spread reduction function need not be submodular. We therefore construct submodular lower and upper bounds and use them in a sandwich-based greedy algorithm. In our experiments on the Congress Twitter network, the algorithm yields lower estimated rumor spread than the MDS heuristic of Yan et al.~\cite{Yan2019} at the deletion budgets tested.

\vspace{1em}

\noindent\textit{Outline}

The remainder of the paper is organized as follows.
Section 2 presents the IC-Hesitation model and its main assumptions. Section 3 formulates the rumor spread minimization problem, analyzes the impact of user hesitation
(Theorem \ref{thm:hesitation}), and establishes the
NP-hardness of the problem (Theorem \ref{thm:np-hard}).
Section 4 establishes two bounding functions
(Theorem \ref{thm:bounding}) and proves their monotonicity
and submodularity (Theorem \ref{thm:submodular-bounds}).
Based on these results, Section 5 develops
the Sandwich Greedy Edge Deletion algorithm
(Algorithm \ref{alg:sandwich-greedy}) and derives its
approximation guarantee (Theorem \ref{thm:sandwich-guarantee}).
Numerical results on two real-world networks are reported
in Section 6. Finally, Section 7 concludes the paper.

\section{Model Description}
Let $G=(V,E)$ be a directed graph with node set $V$ representing users and directed edge set $E$. Each edge $(u,v)\in E$ has a transmission probability $p_{uv}\in [0,1]$. Each node $v$ has a sharing probability $q_v\in [0,1]$. After receiving the rumor, a node remains hesitant for one time step and then decides whether to share it. Write $P=\{p_{uv}:(u,v)\in E\}$ and $Q=\{q_v: v \in V\}$. As in the classical IC model, a designated set of nodes, called the seed set, carries the rumor initially.

IC-Hesitation has three principal states, Inactive, Hesitant, and Active, and a terminal state, Inactive*. Initially, the seeds are Active and all other nodes are Inactive. Each Active node makes one attempt to transmit the rumor to each Inactive out-neighbor along edge $(u,v)$ with probability $p_{uv}$. Upon successful transmission, node $v$ becomes Hesitant for one time step. It then becomes Active with probability $q_v$ or Inactive* with probability $1-q_v$. After its transmission round, an Active node also enters Inactive* and is counted as having been active. Nodes in Inactive* can no longer receive or transmit the rumor. The process ends when no Active or Hesitant nodes remain.

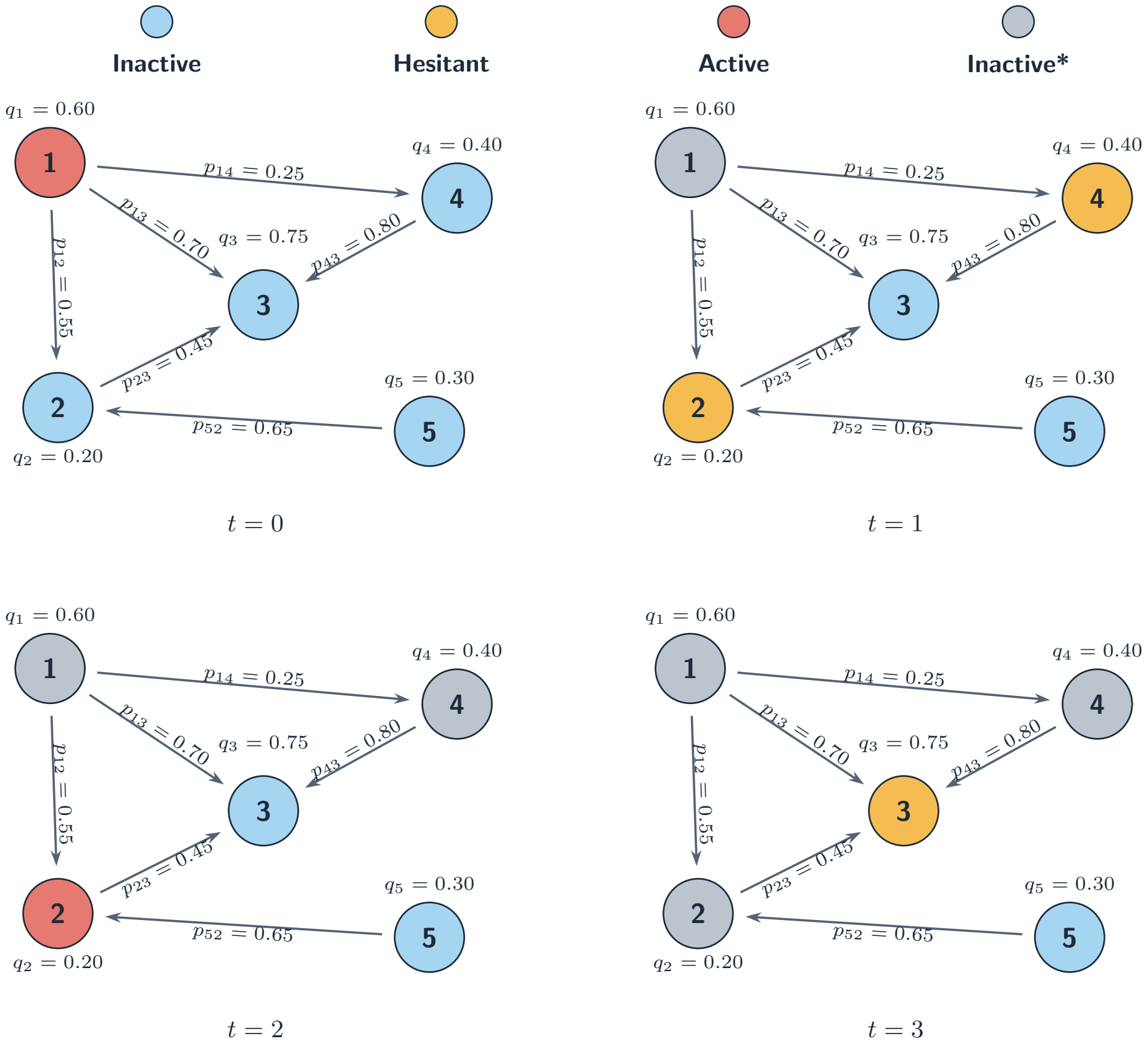
\begin{figure}[H]
\centering
\definecolor{rumorI}{HTML}{A5D5F0}
\definecolor{rumorH}{HTML}{F5BD51}
\definecolor{rumorA}{HTML}{E67A71}
\definecolor{rumorX}{HTML}{BCC4CE}
\definecolor{rumorInk}{HTML}{1D2A39}
\definecolor{rumorEdge}{HTML}{536375}

\newcommand{\icHpanel}[9]{%
  \begin{scope}[shift={(#2,#3)}]

    \foreach \id/\x/\y/\state in {
      1/0/1.80/#5,
      2/0.10/-1.30/#6,
      3/2.70/0/#7,
      4/5.15/1.35/#8,
      5/4.80/-1.60/#9%
    }{
      \node[icperson,fill=rumor\state] (#4v\id) at (\x,\y) {\bfseries\id};
    }

    \node[icq,above=3.2pt of #4v1] {$q_1=0.60$};
    \node[icq,below=2.7pt of #4v2] {$q_2=0.20$};
    \node[icq,above=8.6pt of #4v3] {$q_3=0.75$};
    \node[icq,above=3.2pt of #4v4] {$q_4=0.40$};
    \node[icq,above=3.2pt of #4v5] {$q_5=0.30$};

    \draw[icedge] (#4v1) --
      node[icprob,sloped,above,pos=.50] {$p_{14}=0.25$} (#4v4);

    \draw[icedge] (#4v1) --
      node[icprob,sloped,above,pos=.52] {$p_{12}=0.55$} (#4v2);

    \draw[icedge] (#4v2) --
      node[icprob,sloped,below,pos=.52] {$p_{23}=0.45$} (#4v3);

    \draw[icedge] (#4v1) --
      node[icprob,sloped,above,pos=.52] {$p_{13}=0.70$} (#4v3);

    \draw[icedge] (#4v4) --
      node[icprob,sloped,above,pos=.50] {$p_{43}=0.80$} (#4v3);

    \draw[icedge] (#4v5) --
      node[icprob,sloped,below,pos=.50] {$p_{52}=0.65$} (#4v2);

    \node[font=\small\bfseries,text=rumorInk] at (2.60,-2.76) {$t=#1$};

  \end{scope}%
}

\resizebox{\linewidth}{!}{%
\begin{tikzpicture}[
  icperson/.style={
    circle,draw=rumorInk,line width=.6pt,
    minimum size=8.8mm,inner sep=0pt,outer sep=0pt,
    font=\sffamily\normalsize,text=rumorInk
  },
  icq/.style={
    font=\scriptsize\sffamily\bfseries,
    text=rumorInk,inner sep=0pt,outer sep=0pt
  },
  icedge/.style={
    -{Stealth[length=2mm,width=1.3mm]},
    draw=rumorEdge,line width=.8pt,
    shorten <=1.6mm,shorten >=1.6mm
  },
  icprob/.style={
    font=\scriptsize\bfseries,
    text=rumorInk,
    inner sep=.2pt,
    outer sep=0pt
  },
  icdot/.style={
    circle,draw=rumorInk,line width=.55pt,
    minimum size=4mm,inner sep=0pt
  },
  iclegend/.style={
    font=\sffamily\small\bfseries,
    text=rumorInk,
    align=center
  }
]

  \node[icdot,fill=rumorI] at (1.35,3.58) {};
  \node[iclegend] at (1.35,3.06) {Inactive};

  \node[icdot,fill=rumorH] at (4.95,3.58) {};
  \node[iclegend] at (4.95,3.06) {Hesitant};

  \node[icdot,fill=rumorA] at (8.65,3.58) {};
  \node[iclegend] at (8.65,3.06) {Active};

  \node[icdot,fill=rumorX] at (12.25,3.58) {};
  \node[iclegend] at (12.25,3.06) {Inactive*};

  \icHpanel{0}{0}   {0}    {a}    {A}{I}{I}{I}{I}
  \icHpanel{1}{8.1} {0}    {b}    {X}{H}{I}{H}{I}
  \icHpanel{2}{0}   {-6.4} {c}    {X}{A}{I}{X}{I}
  \icHpanel{3}{8.1} {-6.4} {d}    {X}{X}{H}{X}{I}

\end{tikzpicture}%
}

\caption{Rumor propagation under IC-Hesitation.}
\label{fig:ic-hesitant-propagation}
\end{figure}

Figure~\ref{fig:ic-hesitant-propagation} illustrates one realization on five nodes. At $t=0$, node 1 is Active. At $t=1$, node 1 becomes Inactive*, and nodes 2 and 4 become Hesitant. At $t=2$, node 2 becomes Active and node 4 becomes Inactive*. At $t=3$, node 2 becomes Inactive* and node 3 becomes Hesitant.

IC-Hesitation applies to general directed networks. Following Yan et al.~\cite{Yan2019}, we restrict our analysis to directed acyclic graphs (DAGs). For each node $v\in V$, define two indicator variables $X_v,Y_v\in\{0,1\}$. Here, $X_v=1$ if node $v$ receives the rumor at some
time step $t\geq 1$, excluding the initial assignment
of the rumor to the seed set $S$, and $Y_v=1$ if $v$ ever becomes active, that is, decides to share the rumor. Let $x_v$ and $y_v$ denote the estimated probabilities of these events, respectively, with the convention that $x_v=0$ and $y_v=1$ for $v\in S$. For each edge $(u,v)\in E$, let $A_{uv}$ denote the event that $u$ is activated and the transmission trial on $(u,v)$ succeeds. As in the classical IC model~\cite{Kempe2003}, we assume that the outcome of the transmission trial on $(u,v)$ is independent of whether $u$ receives the rumor and of whether it decides to share it. Hence, $\Pr(A_{uv})=p_{uv}\Pr(Y_u=1)$. Following the probability calculation in~\cite{Yan2019}, we use the following assumption to estimate the probability of receipt.

\begin{assumption}
\label{ass:incoming-independence}
For each node $v\in V\setminus S$, the events $A_{uv}$ for $u\in N^-(v)$ are mutually independent, where $N^-(v)$ denotes the set of in-neighbors of $v$.
\end{assumption}

Under Assumption~\ref{ass:incoming-independence}, the probability that a node $v\notin S$ ever receives the rumor is estimated by $x_v=1-\prod\limits_{u\in N^-(v)}(1-p_{uv}y_u)$, where the empty product equals $1$. In IC-Hesitation, activation after receipt also depends on the node's decision to share.

\begin{assumption}
\label{ass:sharing-independence}
For each node $v \in V \setminus S$, the event that $v$ decides to share the rumor, which occurs with probability $q_v$, is independent of the event that $v$ receives it.
\end{assumption}

Under Assumption~\ref{ass:sharing-independence}, the probability that node $v$ is ever activated is estimated by
\begin{equation}
y_v=
\begin{cases}
1, & v\in S,\\
0, & v\notin S,\ N^-(v)=\varnothing,\\
q_vx_v, & \text{otherwise}.
\end{cases}
\label{eq:activation-probability}
\end{equation}

Let $Z=\sum_{v\in V}Y_v$ denote the number of nodes ever activated. At the end of the process, the expected number of activated nodes is $
\mathbb{E}[Z]
=\mathbb{E}\left[\sum_{v\in V}Y_v\right]
=\sum_{v\in V}\mathbb{E}[Y_v].$ Using the activation probabilities $y_v$ obtained under Assumptions~\ref{ass:incoming-independence} and~\ref{ass:sharing-independence}, we estimate this expectation by $F(G,S)=\sum_{v\in V}y_v$. We refer to this quantity as the estimated number of activated nodes, or the estimated rumor spread.

\section{Problem Formulation and Hesitation Analysis}

IC-Hesitation distinguishes receiving the rumor from the decision to share it. We therefore minimize the estimated number of users who decide to share the rumor, given by $F(G,S)$ in the preceding section. For a set of deleted edges $D\subseteq E$, let $x_v(D)$ and $y_v(D)$ denote the estimated receipt and activation probabilities on $G\setminus D$, respectively, with $x_v=x_v(\varnothing)$, $y_v=y_v(\varnothing)$, and $x_v(D)=0$, $y_v(D)=1$ for $v\in S$. Write $N_D^-(v)=\{u:(u,v)\in E\setminus D\}$ for the in-neighbors of $v$ on $G\setminus D$, and $F(D)=F(G\setminus D,S)=\sum_{v\in V}y_v(D)$. The problem is as follows.

\begin{problem}\label{prob:rsm}
Given a DAG $G=(V,E)$, a seed set $S\subseteq V$, a candidate edge set $E'\subseteq E$, and a budget $k\leq |E'|$, find a set $D^*\subseteq E'$ such that
\[
D^*\in\operatorname*{argmin}_{D\subseteq E',\,|D|\leq k}F(D).
\]
\end{problem}

We first examine how user hesitation affects estimated rumor spread. We compare IC-Hesitation with the standard IC model used in~\cite{Yan2019} on the same graph, with the same seed set and transmission probabilities $p_{uv}$. Standard IC has no separate sharing probability $q_v$. Let $y_v^{\mathrm{IC}}(D)$ denote the estimated probability that node $v$ is ever activated under standard IC on $G\setminus D$, computed from~\eqref{eq:activation-probability} with $q_v=1$ for all $v\in V$. Set $F_{\mathrm{IC}}(D)=\sum_{v\in V}y_v^{\mathrm{IC}}(D)$.

\begin{theorem}\label{thm:hesitation}
For every $D\subseteq E'$ and $v\in V$, we have $y_v(D)\leq y_v^{\mathrm{IC}}(D)$. Consequently, $F(D)\leq F_{\mathrm{IC}}(D)$.
\end{theorem}

\begin{proof}
Consider the nodes of the DAG $G\setminus D$ in topological order. For $v\in S$, we have $y_v(D)=y_v^{\mathrm{IC}}(D)=1$. For $v\notin S$, suppose that $y_u(D)\leq y_u^{\mathrm{IC}}(D)$ for every $u\in N_D^-(v)$. The probability recurrences give
\[
x_v(D)=1-\prod_{u\in N_D^-(v)}(1-p_{uv}y_u(D))\leq 1-\prod_{u\in N_D^-(v)}(1-p_{uv}y_u^{\mathrm{IC}}(D))
=y_v^{\mathrm{IC}}(D).
\]
Since $0\leq q_v\leq1$, it follows that $y_v(D)=q_vx_v(D)\leq y_v^{\mathrm{IC}}(D)$. By induction, the inequality holds for every $v\in V$. Summing gives $F(D)\leq F_{\mathrm{IC}}(D)$.
\end{proof}

The inequality is strict if some non-seed user can receive the rumor with positive probability and has a positive probability of declining to share it.

\begin{corollary}\label{cor:strict_hesitation}
If there exists $v\in V\setminus S$ such that $q_v<1$ and $x_v(D)>0$, then $F(D)<F_{\mathrm{IC}}(D)$.
\end{corollary}

\begin{proof}
Since $y_v(D)=q_vx_v(D)<x_v(D)\leq y_v^{\mathrm{IC}}(D)$, Theorem~\ref{thm:hesitation} gives $F(D)<F_{\mathrm{IC}}(D)$.
\end{proof}

Define the spread reduction function by $g(D)=F(\varnothing)-F(D)$. Since $F(\varnothing)$ is independent of $D$, Problem~\ref{prob:rsm} has the following equivalent formulation.
\begin{problem}\label{problem2}
Given a DAG $G=(V,E)$, a seed set $S\subseteq V$, a candidate edge set $E'\subseteq E$, and a budget $k\leq |E'|$, find a set $D^*\subseteq E'$ such that
\[
D^*\in\operatorname*{argmax}_{D\subseteq E',\,|D|\leq k}g(D).
\]
\end{problem}
The following result establishes the computational difficulty of optimizing this objective.

\begin{theorem}\label{thm:np-hard}
Problem~\ref{prob:rsm} is NP-hard.
\end{theorem}
\begin{proof}
We reduce from CLIQUE, which is NP-complete~\cite{Karp1972}. Given an undirected graph $J=(U,L)$ and an integer $k$, construct a DAG with a seed $s$, a node $a_u$ for each $u\in U$, and a node $b_{uw}$ for each edge $\{u,w\}\in L$. Add the edges $(s,a_u)$, $(a_u,b_{uw})$, and $(a_w,b_{uw})$. Set $E'=\{(s,a_u):u\in U\}$ and take $p_{uv}=q_v=1$ throughout.

Each deletion set $D\subseteq E'$ corresponds to a set of $|D|$ vertices of $J$. Then $g(D)$ equals $|D|$ plus the number of edges between the selected vertices, so $g(D)\leq |D|+\binom{|D|}{2}\leq k+\binom{k}{2}$ for every feasible set. Thus, a set $D\subseteq E'$ with $|D|\leq k$ and $g(D)\geq k+\binom{k}{2}$ exists if and only if $J$ contains a clique of size $k$. The construction takes polynomial time, so Problem~\ref{prob:rsm} is NP-hard.
\end{proof}

Greedy algorithms are a common approach to NP-hard optimization problems. However, the objective $g(D)$ need not be submodular, as the following example shows.

\begin{example}
Consider the DAG with node set $V=\{s,a,b,v\}$ and edge set $E=\{(s,a),(s,b),(a,v),(b,v)\}$. Let $S=\{s\}$ and $E'=\{e_1,e_2\}$, where $e_1=(a,v)$ and $e_2=(b,v)$. Set $p_{uv}=1$ on every edge, $q_a=q_b=1$, and $q_v=1/2$. Then $g(\varnothing)=g(\{e_1\})=g(\{e_2\})=0$ and $g(\{e_1,e_2\})=1/2$. Taking $A=\varnothing$, $B=\{e_1\}$, and $e=e_2$ gives
\[
g(A\cup\{e\})-g(A)=0
<\frac12=g(B\cup\{e\})-g(B).
\]
Thus, $g$ is not submodular on DAGs.
\end{example}

To address this lack of submodularity, we construct two submodular bounds for use in a sandwich-based optimization algorithm.

\section{Submodular Bounding Functions}

To construct submodular bounds for $g(D)$, let $r_v(D)=x_v(\varnothing)-x_v(D)$ denote the reduction in the estimated probability that node $v$ receives the rumor when the edges in $D$ are deleted. Since $y_v(D)=q_vx_v(D)$ for $v\in V\setminus S$ and the seed contributions are fixed, we have $
g(D)=\sum_{v\in V\setminus S}q_vr_v(D).$

For $v\in V\setminus S$, let $\mathcal P_v$ denote the set of directed paths from the seed set $S$ to $v$ with no intermediate seed. For $v\in S$, let $\mathcal P_v$ contain only the path of length $0$ at $v$. For $P\in\mathcal P_v$, let $\mathcal E(P)$ and $\operatorname{Int}(P)$ denote the edge set and the set of intermediate nodes of $P$, respectively. Define the weight of $P$ by
\[
w(P)=\prod_{(u,z)\in\mathcal E(P)}p_{uz}
\prod_{u\in\operatorname{Int}(P)}q_u.
\]

We take the empty product to be $1$. For $D\subseteq E'$ and $v\in V$, let $C_v(D)=\sum_{P\in\mathcal P_v:
\mathcal E(P)\cap D\neq\varnothing}w(P)$ denote the total weight of paths to $v$ that contain at least one edge in $D$. This sum is finite because $G$ is acyclic.

The reduction in receipt probability and the total weight of affected paths give the following bounds.

\begin{definition}\label{defibounds}
For each edge set $D\subseteq E'$, define the following functions.

\begin{enumerate}
    \item The upper bound is
    \[
    \overline g(D)=\sum_{v\in V\setminus S}
    q_v\min\left\{x_v(\varnothing),C_v(D)\right\}.
    \]

    \item The lower bound is
    \[
    \underline g(D)=\sum_{v\in V\setminus S}
    q_v\max_{e\in D}r_v(\{e\}),
    \]
    with the convention that $\max_{e\in\varnothing}r_v(\{e\})=0$.
\end{enumerate}
\end{definition}

The lower bound $\underline g$ uses the reductions obtained by deleting individual edges. The upper bound $\overline g$ uses the weights of paths affected by deletion. The following theorem relates both functions to the objective $g$.

\begin{theorem}\label{thm:bounding}
For every $D\subseteq E'$,
\[
\underline g(D)\leq g(D)\leq\overline g(D).
\]
\end{theorem}

\begin{proof}
When $D=\varnothing$, all three functions equal $0$. Now suppose $D\neq\varnothing$. By monotonicity of the recurrence, induction in topological order gives, for all $A\subseteq B\subseteq E'$, $x_v(B)\leq x_v(A)$ and $y_v(B)\leq y_v(A)$. Hence, for every $e\in D$, we have $x_v(D)\leq x_v(\{e\})$, which implies $r_v(D)\geq\max_{e\in D}r_v(\{e\})$. Summing with weights $q_v\geq0$ over $V\setminus S$ gives $\underline g(D)\leq g(D)$.

For the upper bound, set $a_{uv}=p_{uv}y_u(\varnothing)$ and $b_{uv}=\mathbf{1}_{\{(u,v)\notin D\}}
p_{uv}y_u(D)$. Set $\alpha_u=1$ for $u\in S$ and $\alpha_u=q_u$ for $u\notin S$, with $r_u(D)=0$ for $u\in S$. Since $0\leq b_{uv}\leq a_{uv}\leq1$, we use the following inequality for $0\leq b_i\leq a_i\leq1$:
\[
\prod_i(1-b_i)-\prod_i(1-a_i)
=\sum_i(a_i-b_i)\prod_{j<i}(1-b_j)\prod_{j>i}(1-a_j)
\leq\sum_i(a_i-b_i).
\]
This gives, for each $v\notin S$,
\[
r_v(D)\leq
\sum_{(u,v)\in D}p_{uv}y_u(\varnothing)+
\sum_{(u,v)\in E\setminus D}p_{uv}\alpha_ur_u(D).
\]

Let $W_v=\sum_{P\in\mathcal P_v}w(P)$. For $v\notin S$, grouping paths by their final edge gives $W_v=\sum_{(u,v)\in E}p_{uv}\alpha_uW_u$. The recurrence also gives $y_v(\varnothing)\leq q_v\sum_{(u,v)\in E}p_{uv}y_u(\varnothing)$. Since $y_v(\varnothing)=W_v=1$ for $v\in S$, induction in topological order yields $
y_v(\varnothing)\leq\alpha_vW_v,\ \forall v\in V.$ Similarly, grouping paths by their final edge gives, for $v\notin S$,
\begin{equation}\label{eq:C-recursion}
C_v(D)=
\sum_{(u,v)\in D}p_{uv}\alpha_uW_u+
\sum_{(u,v)\in E\setminus D}p_{uv}\alpha_uC_u(D).
\end{equation}

We have $r_v(D)=C_v(D)=0$ for seeds and for nodes unreachable from $S$. Combining the preceding inequalities with~\eqref{eq:C-recursion} and applying induction in topological order gives $r_v(D)\leq C_v(D)$. We also have $r_v(D)\leq x_v(\varnothing)$, so $
r_v(D)\leq\min\left\{x_v(\varnothing),C_v(D)\right\}$. Summing with weights $q_v$ over $V\setminus S$ yields $g(D)\leq\overline g(D)$.
\end{proof}

We next establish submodularity of the two bounds, which underlies the sandwich approximation.

\begin{theorem}\label{thm:submodular-bounds}
Both $\underline g$ and $\overline g$ are monotone nondecreasing and submodular on $E'$.
\end{theorem}

\begin{proof}
Monotonicity follows from the definitions and the nonnegativity of $r_v(\{e\})$, $w(P)$, $x_v(\varnothing)$, and $q_v$. Let $A\subseteq B\subseteq E'$ and $e\in E'\setminus B$. Set $h_v(D)=\max_{f\in D}r_v(\{f\})$, with $h_v(\varnothing)=0$. Since $h_v(A)\leq h_v(B)$,
\[
\begin{aligned}
h_v(A\cup\{e\})-h_v(A)
&=\max\{0,r_v(\{e\})-h_v(A)\}\\
&\geq\max\{0,r_v(\{e\})-h_v(B)\}\\
&=h_v(B\cup\{e\})-h_v(B).
\end{aligned}
\]
Thus, $h_v$ is submodular by the diminishing returns characterization~\cite[Proposition 2.2]{Bach2013}.

By the definition of $C_v$,
\[
\begin{aligned}
C_v(A\cup\{e\})-C_v(A)
&=\sum_{\substack{P\in\mathcal P_v:e\in\mathcal E(P),\\
\mathcal E(P)\cap A=\varnothing}}w(P)\\
&\geq\sum_{\substack{P\in\mathcal P_v:e\in\mathcal E(P),\\
\mathcal E(P)\cap B=\varnothing}}w(P)\\
&=C_v(B\cup\{e\})-C_v(B),
\end{aligned}
\]
since $A\subseteq B$ and $w(P)\geq0$. Thus, $C_v$ is monotone and submodular. The function $\phi_v(t)=\min\{x_v(\varnothing),t\}$ is concave and nondecreasing on $\mathbb R_{\geq0}$. By Proposition~B.6 in~\cite{Bach2013}, $\phi_v\circ C_v$ is submodular. Both $\underline g$ and $\overline g$ are nonnegative linear combinations of the respective submodular functions and are therefore submodular.
\end{proof}

\section{Edge Deletion Algorithm}

Using the submodular bounds in Definition~\ref{defibounds} and Theorem~\ref{thm:bounding}, we construct a greedy edge deletion algorithm based on sandwich optimization~\cite{Wang2026}.

\begin{algorithm}[h!]
\caption{Sandwich Greedy Edge Deletion}
\label{alg:sandwich-greedy}
\begin{algorithmic}[1]
\Input $G=(V,E)$, seed set $S$, candidate edges $E'$,
budget $k$, probability sets $P,Q$.
\Output Edge deletion set $D^*$.
\ForAll{$h\in\{\underline g,\overline g,g\}$}, 
    \State Initialize $D_h\gets\varnothing$.
    \For{$i=1$ to $k$}
        \State Select
        $e^*\gets\arg\max_{e\in E'\setminus D_h}
        [h(D_h\cup\{e\})-h(D_h)]$.
        \State $D_h\gets D_h\cup\{e^*\}$.
    \EndFor
\EndFor
\State $D^*\gets\arg\max_{D\in
\{D_{\underline g},D_{\overline g},D_g\}}g(D)$.
\State \Return $D^*$.
\end{algorithmic}
\end{algorithm}

By Theorem~\ref{thm:submodular-bounds}, both $\underline g$ and $\overline g$ are monotone nondecreasing and submodular. Hence, for $1\leq k\leq |E'|$, the greedy algorithm achieves an approximation ratio of $\left(1-\frac{1}{e}\right)$ for each bound~\cite{Nemhauser1978,Kempe2003}:
\[
h(D_h)\geq\left(1-\frac{1}{e}\right)
\max_{\substack{D\subseteq E'\\|D|\leq k}}h(D),
\]
for $h\in\{\underline g,\overline g\}$, where $D_h$ denotes the set of $k$ edges selected by the greedy algorithm applied to $h$. Combining this inequality with Theorem~\ref{thm:bounding} gives the following approximation guarantee.

\begin{theorem}\label{thm:sandwich-guarantee}
Let $D^{\mathrm{opt}}$ and $D_{\underline g}^{\mathrm{opt}}$ be optimal solutions for $g$ and $\underline g$, respectively, over $D\subseteq E'$ with $|D|\leq k$. If $g(D^{\mathrm{opt}})>0$, the solution $D^*$ returned by Algorithm~\ref{alg:sandwich-greedy} satisfies
\[
g(D^*)\geq\tau\left(1-\frac{1}{e}\right)
g(D^{\mathrm{opt}}),
\]
where
\[
\tau=\max\left\{
\frac{\underline g(D_{\underline g}^{\mathrm{opt}})}
{g(D^{\mathrm{opt}})},
\frac{g(D_{\overline g})}
{\overline g(D_{\overline g})}
\right\}.
\]
\end{theorem}

\begin{proof}
The choice of $D^*$ and the greedy approximation guarantee for the submodular lower bound give
\[
g(D^*)\geq g(D_{\underline g})
\geq\underline g(D_{\underline g})
\geq\left(1-\frac{1}{e}\right)
\underline g(D_{\underline g}^{\mathrm{opt}}).
\]

Similarly, the upper bound satisfies
\[
\overline g(D_{\overline g})
\geq\left(1-\frac{1}{e}\right)
\overline g(D^{\mathrm{opt}})
\geq\left(1-\frac{1}{e}\right)
g(D^{\mathrm{opt}})>0.
\]

Since $g(D^*)\geq g(D_{\overline g})$, it follows that
\[
g(D^*)\geq
\frac{g(D_{\overline g})}
{\overline g(D_{\overline g})}
\left(1-\frac{1}{e}\right)g(D^{\mathrm{opt}}).
\]
Combining the two bounds proves the claim.
\end{proof}

Theorem~\ref{thm:sandwich-guarantee} relates the approximation guarantee to the tightness of the bounds through the factor $\tau\in[0,1]$. As either ratio defining $\tau$ approaches $1$, the guarantee approaches $1-1/e$.

We now analyze the running time of Algorithm~\ref{alg:sandwich-greedy} on a given DAG. Let $n=|V|$, $m=|E|$, and $m'=|E'|$. For a given deletion set $D$, the recurrences in Section~2 compute $x_v(D)$ and $y_v(D)$ in topological order in $O(n+m)$ time, visiting each node and edge once. During preprocessing, dynamic programming in topological order computes the coefficients $r_v(\{e\})$ and the values $W_v$ in $O(m'(n+m))$ and $O(n+m)$ time, respectively. The greedy procedure for $\underline g$ maintains $h_v(D_{\underline g})=\max_{f\in D_{\underline g}}r_v(\{f\})$, using the update $h_v(D_{\underline g}\cup\{e^*\})=\max\{h_v(D_{\underline g}),r_v(\{e^*\})\}$ after each edge selection. For $\overline g$, computing $C_v(D)$ takes $O(n+m)$ time by~\eqref{eq:C-recursion}. Thus, evaluating a marginal gain for $\underline g$, $\overline g$, or $g$ takes $O(n)$, $O(n+m)$, or $O(n+m)$ time, respectively. Following the greedy complexity analysis in~\cite{Chen2014}, each procedure performs $k$ iterations and considers at most $m'$ candidate edges per iteration. The total running time of Algorithm~\ref{alg:sandwich-greedy} is therefore $O(km'(n+m))$.

\section{Numerical Experiments}

\subsection{Datasets}

To evaluate the performance of
Algorithm~\ref{alg:sandwich-greedy},
we conduct experiments on two real-world directed networks
described below.

\begin{itemize}
    \item \textbf{Email-Eu:} The email-Eu-core-temporal-Dept3 dataset\footnote{\url{https://snap.stanford.edu/data/email-Eu-core-temporal.html}} records $12,216$ timestamped email events among $89$ members of a European research institution over $802$ days. We aggregated events by ordered sender-recipient pair, yielding $1,506$ directed edges. We stored the email count on each edge and assigned transmission probabilities separately. Diffusion followed discrete simulation steps independently of the email timestamps.
    \item \textbf{Congress Twitter:} The Congress-Twitter dataset\footnote{\url{https://snap.stanford.edu/data/congress-twitter.html}} contains $475$ members of the $117$th U.S. Congress and $13,289$ directed edges.
\end{itemize}

For both networks, we removed self-loops and assigned
random ranks from $0,\ldots,|V|-1$ to lexicographically
ordered node identifiers. A DAG was constructed by retaining
only edges $u\to v$ satisfying
$\operatorname{rank}(u)<\operatorname{rank}(v)$.
Seed nodes were selected in decreasing order of total
degree $d_{\mathrm{in}}(v)+d_{\mathrm{out}}(v)$, with ties
broken lexicographically. The candidate edge set $E'$ was
uniformly sampled without replacement from edges $(u,v)$
satisfying $y_u>0$, $p_{uv}>0$, and $v\notin S$.
Table~\ref{tab:experimental_settings} summarizes the
preprocessed networks and experimental parameters.

\begin{table}[H]
    \centering
  \caption{Network sizes and edge-deletion settings for the Email-Eu and Congress Twitter DAGs.}
    \label{tab:experimental_settings}
    \begin{tabular}{lccccccc}
        \toprule
        Dataset & $|V|$ & $|E|$ & $p$ & $q$ & $|S|$ & $|E'|$ & $k$ \\
        \midrule
        Email-Eu        & 89  & 741   & $[0.05,\,0.15]$ & $[0.40,\,0.70]$ & 6 & 300   & 120 \\
        Congress Twitter & 475 & 6{,}789 & $[0.05,\,0.15]$ & $[0.45,\,0.75]$ & 6 & 1{,}000 & 300 \\
        \bottomrule
    \end{tabular}
\end{table}

We compare Algorithm~\ref{alg:sandwich-greedy} with four edge deletion methods.

\begin{itemize}
    \item \textbf{Random}:
    Within each experimental repeat, generate three random permutations of $E'$. For each budget $k$, delete the first $k$ edges of each permutation and average the resulting spread over the three permutations. Reuse the same three permutations across all budgets within that repeat.
    \item \textbf{Out-Degree}\cite{Kempe2003}:
    Assign each candidate edge $e=(u,v)$, directed from $u$ to $v$, the score $d_{\mathrm{out}}(u)+d_{\mathrm{out}}(v)$, where both degrees are measured on the initial DAG. Rank the edges once in decreasing
    order of this score and delete the first $k$ edges.
    \item $\mathrm{\textbf{MDS}}_{\mathrm{IC}}$\cite{Yan2019}:
At each step, delete the candidate edge with the highest standard IC score on the residual DAG. Use IC-Hesitation to evaluate the estimated rumor spread after deletion.
    \item $\mathrm{\textbf{MDS}}_{\mathrm{H}}$:
Apply the same deletion rule with IC-Hesitation scores that account for the sharing probability $q_u$ of each sender $u$. Recompute the scores after each deletion until $k$ edges have been removed.
\end{itemize}

\subsection{Results}

\begin{figure}[htbp]
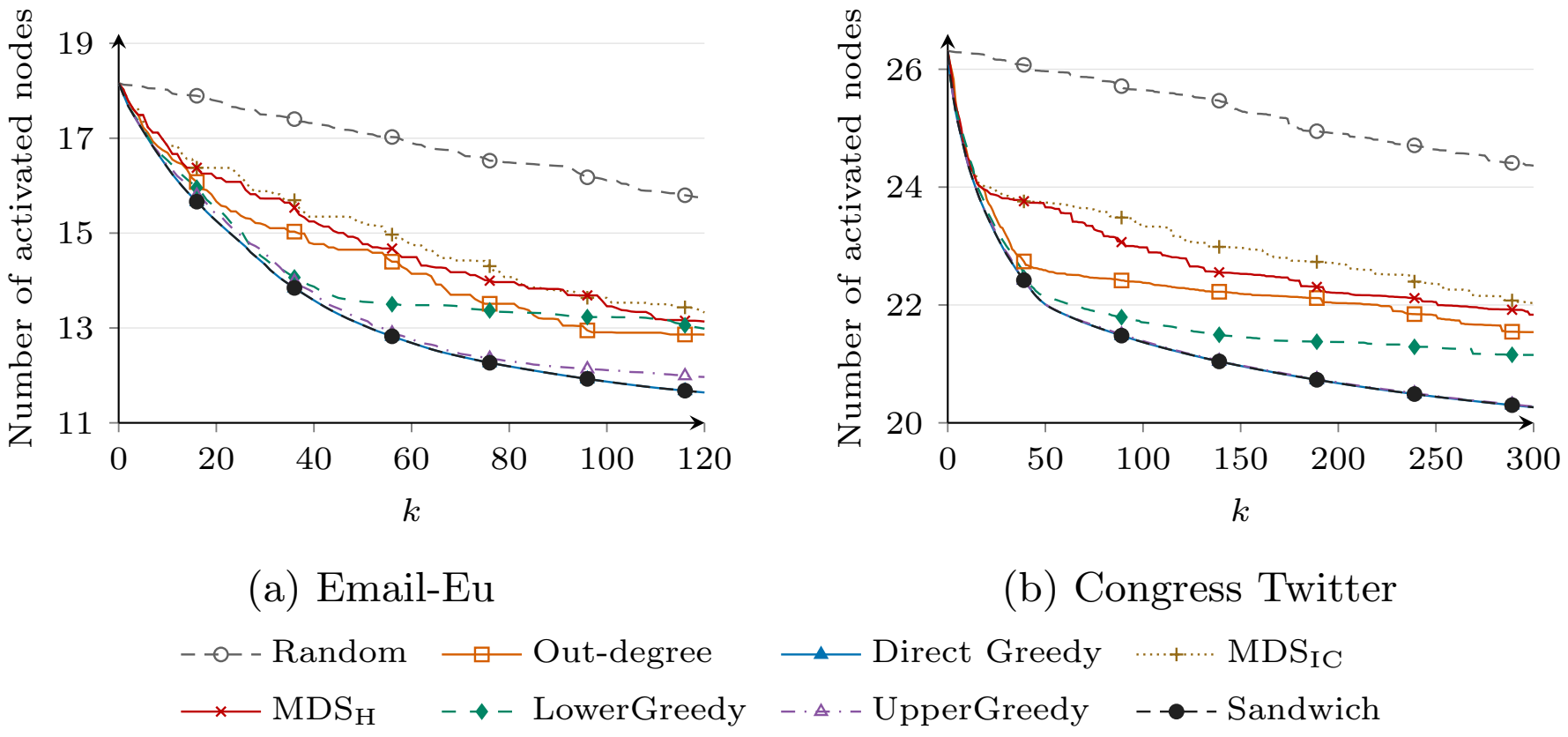

  \centering

  \begin{minipage}[t]{0.49\linewidth}
    \centering
    \ICpanel{IC_Hesitant_Email.csv}{20}{
      xmin=0, xmax=120,
      xtick={0,20,40,60,80,100,120},
      ymin=11, ymax=19.2,
      ytick={11,13,15,17,19},
      legend to name=icSharedLegend}
    \par\smallskip{\small (a) Email-Eu}
  \end{minipage}\hfill%
  \begin{minipage}[t]{0.49\linewidth}
    \centering
    \ICpanel{IC_Hesitant_Twitter.csv}{50}{
      xmin=0, xmax=300,
      xtick={0,50,100,150,200,250,300},
      ymin=20, ymax=26.6,
      ytick={20,22,24,26},
      legend to name=icTwitterLegend}
    \par\smallskip{\small (b) Congress Twitter}
  \end{minipage}

  \par\smallskip
  \pgfplotslegendfromname{icSharedLegend}
  \par
  \caption{Estimated number of activated nodes as a function of the number of edges deleted by each algorithm on the Email-Eu and Congress Twitter networks.}\label{thuc-nghiem-edge-deletion}
\end{figure}
Figure~\ref{thuc-nghiem-edge-deletion} shows that Sandwich attains the lowest estimated rumor spread among the methods compared at every tested deletion budget $k$ on both networks. At most budgets, Direct Greedy attains the same value. Accounting for user-specific sharing probabilities in the MDS edge selection rule reduces estimated rumor spread relative to standard IC scoring. The greedy methods based on the lower and upper bounds also achieve larger reductions than MDS at several budgets on both networks.

Next, we examine the impact of user hesitation on rumor propagation without edge deletion. Using the networks, seed sets and edge transmission probabilities described in Table~\ref{tab:experimental_settings}, we compare the standard IC model with two configurations of IC-Hesitation through $75$ paired Monte Carlo simulations~\cite{Robert2004} on each network. These simulations follow the original stochastic diffusion
process of the IC-Hesitation model without relying on
the independence-based approximation introduced in Section 2. For each IC-Hesitation configuration, the sharing probabilities $q_v$, $v\in V\setminus S$, are sampled once from Uniform$(0.7,0.9)$ or Uniform$(0.3,0.7)$, respectively, and kept fixed across all simulations, with $q_v=1$ for all $v\in S$. We consider three evaluation metrics: Activated, the number of nodes that have been activated, including seeds; Received, the number of non-seed nodes that have received the rumor; and $T_{\mathrm{stop}}$, the number of time steps until the propagation process terminates. The results are reported in Table~\ref{tab:hesitancy-both-networks}.

\begin{table}[htbp]
  \centering
  \small
  \caption{Impact of user hesitation on rumor propagation
  (mean $\pm$ standard deviation).}
  \label{tab:hesitancy-both-networks}
  \begin{tabular}{@{}l *{3}{@{\hspace{1.5em}}c}@{}}
    \toprule
    Model & Activated & Received & $T_{\mathrm{stop}}$ \\
    \midrule
    \multicolumn{4}{@{}l}{\textbf{Email-Eu Department~3}} \\
    \addlinespace[0.2em]
    Standard IC
      & $33.47 \pm 6.39$ & $27.47 \pm 6.39$ & $4.33 \pm 1.02$ \\
    IC-Hesitation, $q_v \in [0.7, 0.9]$
      & $26.72 \pm 5.71$ & $25.33 \pm 6.33$ & $7.01 \pm 1.77$ \\
    IC-Hesitation, $q_v \in [0.3, 0.7]$
      & $16.76 \pm 3.67$ & $21.73 \pm 5.36$ & $5.49 \pm 1.30$ \\
    \midrule
    \multicolumn{4}{@{}l}{\textbf{Congress Twitter}} \\
    \addlinespace[0.2em]
    Standard IC
      & $50.28 \pm 13.22$ & $44.28 \pm 13.22$ & $5.20 \pm 1.17$ \\
    IC-Hesitation, $q_v \in [0.7, 0.9]$
      & $35.65 \pm 9.22$ & $37.67 \pm 10.93$ & $8.15 \pm 2.22$ \\
    IC-Hesitation, $q_v \in [0.3, 0.7]$
      & $20.20 \pm 5.23$ & $29.55 \pm 7.46$ & $6.48 \pm 1.80$ \\
    \bottomrule
  \end{tabular}
\end{table}

On both networks, fewer nodes received the rumor on average
under IC-Hesitation than under standard IC.
The mean number of activated nodes also decreased,
as expected from Corollary~\ref{cor:strict_hesitation},
with a greater reduction than that observed in rumor receipt. The configuration with lower sharing probabilities yielded smaller mean counts for both metrics. Both IC-Hesitation configurations had longer mean stopping times than standard IC.

\section{Conclusion}
In this paper, we investigate the rumor spread minimization
problem through edge deletion under the IC-Hesitation model.
To address the non-submodularity of the objective function,
we construct two submodular bounding functions and develop
a Sandwich Greedy algorithm with an approximation guarantee.
Numerical results on two real-world networks show that
the proposed algorithm outperforms the considered heuristic
methods and that user hesitation reduces the estimated
rumor spread.
Future work will focus on extending the proposed approach
to general directed networks and investigating the relationship
between model parameters and real-world rumor propagation
patterns.


\begin{thebibliography}{99}

\bibitem{Bach2013}
Bach, F.: Learning with submodular functions: A convex optimization
perspective. Foundations and Trends in Machine Learning
\textbf{6}(2--3), 145--373 (2013).

\bibitem{Chen2013}
Chen J. J., Liu Y., Shen B., Yuan W.: {An epidemic model of rumor diffusion in online social networks}.  The European Physical Journal B, \textbf{86} (29), 7 pp. (2013).

\bibitem{Chen2014}
Chen, W., Castillo, C., Lakshmanan, L.V.:
Information and influence propagation in social networks.
Morgan \& Claypool Publishers, xv+161 pp. (2014).

\bibitem{Dietz1967}
Dietz K.: Epidemics and Rumours: A Survey. J. of the Royal Statistical Society. Series A, \textbf{130} (4), 505--528 (1967).

\bibitem{Dung2026}
Dung, H.P., Ly, D.K.: Minimizing cumulative infections in SIS epidemic models over networks via an edge deletion algorithm.
In: Proceeding of 11th International Conference on Micro-Electronics, Electromagnetics and Telecommunications (ICMEET).
Lecture Notes in Electrical Engineering, to appears (2026).

\bibitem{Kempe2003}
D. Kempe, J. M. Kleinberg, and E. Tardos: {Maximizing the spread of influence through a social network}, Proceedings of the 9th ACM SIGKDD International Conference on Knowledge Discovery and Data Mining (KDD), pp. 137-146 (2003).

\bibitem{Kempe2015} 
D. Kempe, J. Kleinberg, E. Tardos: {Maximizing the Spread of Influence through a Social Network}, Theory of Computing, 11 (4), pp. 105-147 (2015).

\bibitem{Khanh2026}
Khanh, T.T., Cho, D.X., Dung, H.P.:
A Novel Discrete-Time Model of Information Diffusion on Social Networks Considering Users Behavior.
In: Proceedings of the 40th International Conference on Information Networking (ICOIN),
pp. 650--655. IEEE (2026).

\bibitem{Karp1972}
Karp, R.M.: Reducibility among combinatorial problems.
In: Miller, R.E., Thatcher, J.W., Bohlinger, J.D. (eds.)
Complexity of Computer Computations, pp. 85--103.
Springer, Boston, MA (1972).

\bibitem{Mieghem2009}
Mieghem, P.V., Omic, Jasmina, Kooij, Robert: Virus Spread in Networks. IEEE/ACM Transactions on Networking \textbf{17}(1), 1--14 (2009).

\bibitem{Mieghem2012}
Mieghem, P.V., Cator, Eric:
Epidemics in networks with nodal self-infection and the epidemic threshold.
Physical Review E \textbf{86}, 016116 (2012).

\bibitem{Nemhauser1978}
Nemhauser, G.L., Wolsey, L.A., Fisher, M.L.:
An analysis of approximations for maximizing submodular
set functions---I. Mathematical Programming
\textbf{14}, 265--294 (1978).

\bibitem{Nowzari2016}
Nowzari, C., Preciado, V.M., Pappas, G.J.:
Analysis and control of epidemics: A survey of spreading processes on complex networks.
IEEE Control Syst. \textbf{36}, 26--46 (2016).

\bibitem{Pare2020}
Pare, P.E., Liu, J., Beck, C., Kirwan, B., Basar, T.:
Analysis, Estimation, and Validation of Discrete-Time Epidemic Processes.
IEEE Transactions on Control Syst. Tech. \textbf{28}(1), 79--93 (2020).

\bibitem{Pastor-Satorras2015}
Pastor-Satorras, R., Castellano, C., Van Mieghem, P., Vespignani, A.:
Epidemic processes in complex networks.
Rev. Mod. Phys. \textbf{87}, 925--979 (2015).

\bibitem{Pearce2000}
Pearce, C. E. M.: The exact solution of the general stochastic rumour,
Mathematical and Computer Modelling, \textbf{31}, 289--298 (2000).

\bibitem{Pham2019}
Pham, C.V., Phu, Q.V., Hoang, H.X., Pey, J., Thai, My T.:
Minimum budget for misinformation blocking in online social networks.
J. Comb. Optim. \textbf{38}, 1101--1127 (2019).

\bibitem{Phuc2026}
Phuc, N.H., Ly, D.K., Dung, H.P.:
A novel approach for the SDIR epidemic model on online social networks. In: Proceedings of the 2026 Asian Conference on Communication and Networks (ASIANComNet 2026), IEEE, (2026).

\bibitem{Robert2004}
Robert, C.P., Casella, G.:
Monte Carlo statistical methods.
2nd edn. Springer, New York (2004).

\bibitem{Shakarian2015}
Shakarian P., Bhatnagar A.,  Aleali A., Shaabani E., Guo R.: {Diffusion in Social Networks}. Springer, 2015, xi+101 pp.

\bibitem{Tong2017}
Tong G., Wu W., .Guo L., Li D., Liu C., Liu B., Du D.-Z.: An efficient randomized algorithm for rumor blocking in online social networks. IEEE INFOCOM 2017 - IEEE Conference on Computer Communications, Atlanta, GA, USA, pp. 1-9, (2017).

\bibitem{Wang2026}
Wang, J., Wu, Y., Wang, X., Zhang, Y., Qin, L.,
Zhang, W., Lin, X.:
Efficient and cost-effective influence and blocker minimization.
The VLDB Journal \textbf{35}, 53 (2026).

\bibitem{Yan2019}
Yan, R., Li, Y., Wu, W., Li, D., Wang, Y.:
Rumor blocking through online link deletion on social networks.
ACM Transactions on Knowledge Discovery from Data
\textbf{13}(2), Article 16, 26 pages (2019).

\bibitem{Yi2022}
Yi Y., Shan L., Pare P, Johansson K. H.: Edge deletion algorithms for minimizing spread in SIR epidemic models. SIAM J. Control and Opti., 60.2, pp. 246--273 (2022).

\bibitem{Zhang2013} 
Zhang H., Dinh T. N., and Thai M. T.: Maximizing the Spread of Positive Influence in Online Social Networks., 2013 IEEE 33rd International Conference on Distributed Computing Systems, Philadelphia, PA, USA, pp. 317-326 (2013).

\end{thebibliography}
\end{document}